\documentclass[final,5p,times,twocolumn,lefttitle]{elsarticle}

\usepackage{amsmath}
\usepackage{mathpazo}
\usepackage{amssymb}
\usepackage{lipsum}
\usepackage{setspace}
\usepackage{graphicx} 
\usepackage{subcaption}
\usepackage[export]{adjustbox} 
\usepackage{algorithm}
\usepackage{algorithmic}
\usepackage{tikz}
\usetikzlibrary{shapes.geometric, arrows}
\usepackage{enumitem}
\usepackage{rotating}
\usepackage[hidelinks]{hyperref}
\usepackage{float}
\usepackage{stfloats}
\usepackage{xurl}
\usepackage{amsmath}
\usepackage{placeins}
\usepackage{booktabs}
\usepackage{tabularx}
\usepackage{array}
\usepackage{multirow}
\usepackage[font=small,labelfont=normalfont,justification=centering]{caption}
\usepackage[justification=centering]{caption}
\usepackage{etoolbox}
\usepackage{fancyhdr}
\usepackage{lastpage}
\makeatletter
\patchcmd{\MaketitleBox}{\normalsize\elsauthors\par\vskip10pt}{\normalsize\elsauthors\par\vskip4pt}{}{}
\patchcmd{\MaketitleBox}{\footnotesize\itshape\elsaddress\par\vskip36pt}{\footnotesize\itshape\elsaddress\par\vskip4pt}{}{}
\patchcmd{\MaketitleBox}{\hrule\vskip12pt}{\vskip0pt}{}{}
\patchcmd{\MaketitleBox}{\hrule\vskip12pt}{\vskip12pt}{}{}
\patchcmd{\keyword}{\textit{\@elsarticlekwdtitle\@elsarticlekeywordtitlesep}}{\textbf{\@elsarticlekwdtitle\@elsarticlekeywordtitlesep}}{}{}
\makeatother

\fancypagestyle{pprintTitle}{\fancyhf{}}

\begin{document}

\begin{frontmatter}



  \title{\texorpdfstring{%
      \parbox[t]{\textwidth}{\raggedright
        \vspace*{-0.15in}
        {\small\textbf{}}\\[0.25em]
        \rule{\textwidth}{0.6pt}\\[0pt]
        \colorbox{gray!30}{\parbox{0.45\textwidth}{\strut\textbf{RESEARCH ARTICLE}}}\\[1.5em]
        {\LARGE\bfseries Hybrid Semantic Structural Retrieval for In-Context Learning in LLM-Based Software Vulnerability Detection}
  }}{Hybrid Semantic–Structural Retrieval for In-Context Learning in LLM-Based Software Vulnerability Detection}}



  \author{\textbf{Junaid Akram}\fnref{aff1}}
  \author{\textbf{Orangzaib Khan}\fnref{aff2}}
  \author{\textbf{Rabail Asghar}\fnref{aff2}}
  \author{\textbf{Zaheer Ahmad}\fnref{aff3}}
  \author{\textbf{Mohammad Shidujaman} \corref{cor1} \fnref{aff4}}
  \ead{shidujaman@iub.edu.bd}

  \cortext[cor1]{Corresponding author}
  \fntext[aff1]{University of Nottingham Ningbo, China (UNNC)}
  \fntext[aff2]{COMSATS University Islamabad, Lahore Campus, Pakistan}
  \fntext[aff3]{Huazhong University of Science and Technology, China}
  \fntext[aff4]{Independent University Bangladesh (IUB), Dhaka, Bangladesh }

\begin{abstract}
\textbf{Context:} Software vulnerabilities pose a significant security risk, and large language models (LLMs) have shown promise for detecting them. In-context learning (ICL) enables LLMs to perform vulnerability detection using relevant examples without additional model training. However, sequence-based ICL methods rely primarily on textual code representations and may overlook the structural and semantic relationships needed to identify complex vulnerabilities. \textbf{Objective:} This study introduces Graph-Augmented In-Context Learning (GA-ICL), an approach that combines source-code structure and semantic representations to support LLM-based software vulnerability detection. \textbf{Method:} GA-ICL extracts control-flow and data-flow properties from lightweight source-code graphs and combines them with semantic embeddings generated by Sentence Transformer models. A hybrid retrieval strategy selects demonstration examples using both semantic similarity and graph-aware structural similarity. The retrieved examples are incorporated into prompts for the LLM, without further model fine-tuning. \textbf{Results:} Experiments across five datasets show that GA-ICL consistently improves vulnerability detection performance over the baseline models, particularly in precision, recall, and F1-score. In terms of absolute improvement, the proposed framework achieves gains of 18.97\% on Devign, 22.83\% on BigVul, 49.41\% on REVEAL, 4.16\% on FFmpeg, and 1.80\% on QEMU. \textbf{Conclusion:} Combining semantic and graph-aware structural retrieval provides a promising way to select relevant in-context examples and improve LLM-based software vulnerability detection without additional model training.

  \end{abstract}




\end{frontmatter}



\section{Introduction}

Software systems have become the backbone of modern society, supporting critical infrastructures such as healthcare, finance, transportation, education, manufacturing, communication, and national defence. As organizations increasingly depend on software-driven technologies, ensuring the security and reliability of these systems has become a major challenge in computer science. Software vulnerabilities represent weaknesses or flaws within source code that can be exploited by attackers to gain unauthorized access, disrupt services, manipulate sensitive information, or compromise the confidentiality, integrity, and availability of software systems. Common vulnerabilities include buffer overflows, injection attacks, race conditions, memory management errors, authentication flaws, improper input validation, and insecure resource handling. The consequences of such vulnerabilities can extend beyond technical failures, resulting in financial losses, reputational damage, legal liabilities, and threats to critical infrastructure. As software projects continue to increase in size and complexity, manual security assessment becomes impractical. Consequently, automated software vulnerability detection has emerged as an important research area in software engineering and cybersecurity.

Existing vulnerability detection research has explored comprehensive program representations to identify vulnerable code more effectively, particularly by considering semantic and structural characteristics of source programs \cite{zhou2019devign}. The availability of large-scale vulnerability datasets containing real-world C/C++ source-code samples, vulnerability information, and associated code changes has further supported the development and evaluation of automated detection techniques \cite{fan2020bigvul}. In addition, advances in pre-trained models for programming languages have enabled more effective learning of source-code representations, providing a foundation for automated analysis of complex software artifacts \cite{feng2020codebert}. In the last decade, several approaches have been proposed to automate software vulnerability detection, including static analysis, dynamic analysis, symbolic execution, rule-based security scanners, and machine-learning-based classification techniques. Static analysis examines source code without executing the program and can efficiently analyze large quantities of code to identify potentially vulnerable programming patterns. However, it may generate false-positive results because accurately modeling runtime behavior, execution environments, and complex interactions between program components can be difficult.

Dynamic analysis addresses some of these limitations by executing software in controlled environments and monitoring its runtime behavior, but it can be computationally expensive, requires effective test cases, and may fail to identify vulnerabilities located on insufficiently explored execution paths. Machine learning techniques have therefore been investigated to automatically learn vulnerability patterns from source-code datasets. With the development of code-oriented pre-trained models, approaches such as CodeT5 have demonstrated the ability to learn richer representations of source code and support different code understanding and generation tasks \cite{wang2021codet5}. Large Language Models (LLMs) have further expanded these capabilities by learning general-purpose representations from large-scale textual and programming data. One particularly important capability is in-context learning, where models can perform new tasks using a small number of examples provided directly within the input prompt without requiring parameter updates or complete retraining \cite{brown2020fewshot}. This capability is attractive for vulnerability detection because vulnerability patterns and software projects continuously evolve. Recent research has consequently investigated the combination of graph information and in-context learning with LLMs, demonstrating the potential of incorporating structural program information into LLM-based vulnerability detection \cite{grace2024}.

Code Property Graphs (CPGs) provide a structured representation that combines important program properties, including abstract syntax, control flow, and data flow, and have been investigated as an effective representation for vulnerability analysis \cite{yamaguchi2014}. For example, approaches that fuse language models with graph neural networks have demonstrated the potential of combining semantic representations with structural program information for identifying vulnerable code \cite{liu2025vullmgnn}. In addition, multimodal retrieval and hierarchical decision-making strategies have been investigated to improve the selection and interpretation of relevant information during vulnerability detection \cite{liucoderag2026}.

Despite these advances, another important challenge is the effective selection of relevant contextual information for LLM-based vulnerability detection. Providing inappropriate or unrelated examples within a prompt can reduce the quality of model predictions, while relying only on a limited number of manually selected demonstrations may fail to represent the diverse vulnerability patterns present in real-world software. Retrieval-based approaches have therefore emerged as an effective mechanism for selecting relevant examples and providing additional contextual information to LLMs. Recent work has investigated retrieving and refining contextual information to improve LLM-based vulnerability detection, demonstrating the importance of selecting informative examples during the prediction process \cite{rlv2026}. Similarly, retrieval-augmented few-shot prompting has been studied as an alternative to conventional fine-tuning, highlighting the potential of dynamically providing relevant vulnerability examples without continuously updating model parameters \cite{trad2025retrieval}. These developments suggest that retrieval mechanisms can enhance the adaptability of LLM-based vulnerability detection while reducing dependence on extensive retraining. Machine-learning-based vulnerability detection research has also emphasized the importance of automated and scalable techniques capable of identifying vulnerabilities across diverse software projects \cite{zhou2024llmvulnerability}.

Traditional approaches often produce high false-positive rates, require extensive manual feature engineering, and fail to generalize effectively across different software projects and programming languages. Although Large Language Models (LLMs) have significantly improved source code understanding and have shown promising performance in software vulnerability detection through In-Context Learning (ICL), most existing approaches rely primarily on sequential token representations of source code. These sequence-based representations capture lexical and syntactic information but often overlook the structural and semantic relationships within programs that are essential for identifying complex vulnerabilities.  Consequently, current LLM-based vulnerability detection methods may fail to identify vulnerabilities that depend on complex program behavior, reducing their detection accuracy, robustness, and reliability. These limitations highlight a significant research gap in developing vulnerability detection techniques that can effectively utilize both semantic understanding and structural program information while maintaining the flexibility and efficiency of Large Language Models.

To address these limitations, this research proposes a Graph-Augmented In-Context Learning (GA-ICL) framework for software vulnerability detection that integrates semantic and structural information from source code. The methodology begins with collecting, cleaning, and standardizing labeled source-code functions from datasets. Each function is represented using semantic embeddings generated by a BGE-based model and lightweight graph-based features that capture programming structures without constructing complete program graphs. Semantic and structural similarities are calculated using cosine similarity and combined through a hybrid retrieval mechanism, with respective weights of 90\% and 10\%. The six highest-ranked examples are selected as in-context demonstrations for each target function. These examples, their vulnerability labels, and a compact structural summary of the target code are incorporated into a graph-augmented prompt. The resulting prompt is supplied to Qwen 2.5-Coder to classify the target function as safe or vulnerable. A strict prediction parser converts the model responses into standardized labels for consistent evaluation. Performance is assessed using accuracy, precision, recall, and F1-score across the selected datasets and compared with a baseline retrieval approach. Overall, the framework investigates whether combining semantic retrieval with structural evidence can provide more relevant demonstrations and improve LLM-based vulnerability detection.

The major contributions of this research are summarized as follows:

\begin{enumerate}
  \item  This study proposes a unified vulnerability detection framework combining semantic information with lightweight graph-based features to capture source-code meaning, control-flow constructs, and memory-related patterns.

  \item A hybrid retrieval mechanism ranks examples by semantic and structural similarity, selecting relevant source-code functions as contextual evidence for distinguishing vulnerable and safe code.

  \item The proposed framework provides a unified mechanism for combining semantic and structural information. This integration improves the ability of the retrieval process to capture different characteristics of the source-code vulnerability patterns.

  \item A rank-based decision mechanism is incorporated into the proposed framework so that highly relevant retrieved examples have greater influence on the final classification than less relevant examples.

  \item It supports vulnerability detection in different source-code contexts. By this it's easy to examine whether the combination of the semantic and structural information remains useful when the characteristics of the underlying code vary.
\end{enumerate}


\section{Related Work}

Related work is categorized based on variant nature of algorithms and techniques.

\subsection{Machine Learning-Based Vulnerability Detection}

The development of machine learning for vulnerability detection was subsequently extended toward graph-based learning. Sicong Cao et al.~\cite{bgnn4vd2021} investigated bidirectional graph neural-network representations for vulnerability detection, demonstrating the importance of modelling relationships among program elements. Further research investigated graph neural networks with mechanisms for improving both vulnerability detection and explanation, highlighting the importance of structural information and interpretability in automated security analysis \cite{coca2024}.

Memory-related vulnerabilities were also investigated using flow-sensitive graph neural networks, demonstrating the importance of data-flow and memory-related relationships for security analysis \cite{mvd2022}. Transformer-based approaches provided another important development in vulnerability detection. Transformer models were investigated for vulnerability detection at edit time, including zero-shot, few-shot, and fine-tuning settings, demonstrating the flexibility of pretrained Transformer architectures for software security tasks \cite{editvul2023}. Other neural approaches investigated temporal convolutional architectures for learning vulnerability-related patterns from source-code representations \cite{bitcn2023}. DeepWukong further demonstrated the use of deep graph neural networks for statically detecting software vulnerabilities, reinforcing the importance of structural program representations \cite{deepwukong2021}. Path-sensitive representations were also investigated to improve vulnerability detection. PathCode explored code embedding through contrastive learning while considering path-sensitive program information \cite{pathcode2022}. Similarly, control-flow-related vulnerabilities were investigated using graph embedding techniques that explicitly model control-flow characteristics of programs \cite{controlflowgraph2019}. These approaches demonstrate that vulnerability detection can benefit from representations that capture relationships beyond simple lexical information.

Early machine learning studies also investigated conventional learning algorithms for vulnerability classification. Chernis and Verma examined machine learning methods for software vulnerability detection, demonstrating the feasibility of using automatically extracted source-code characteristics for security analysis \cite{mlvuln2018}. Statement-level vulnerability detection was later investigated using relational graph convolutional networks and subgraph embeddings, allowing vulnerability-related relationships to be captured at a finer granularity \cite{wang2021funded}. Recent work has further investigated retrieval and knowledge-based approaches for vulnerability detection. Xueying Du et al.~\cite{vulrag2026} proposed Vul-RAG which explored knowledge-level Retrieval-Augmented Generation for enhancing LLM-based vulnerability detection, indicating the increasing importance of external contextual knowledge during security analysis. Comprehensive code graphs have also been represented using tensor-based approaches, demonstrating another mechanism for learning structural characteristics of source code \cite{vdotr2023}. Deep learning was additionally applied to vulnerability detection in specific software domains. Web application variants were analysed using deep learning to identify vulnerable components \cite{webvuln2020}.

Lightweight deep-neural approaches were proposed to assist vulnerability discovery while reducing computational requirements \cite{lightvuln2019}.
Cross-domain vulnerability detection further explored graph embedding and domain adaptation to improve the transfer of vulnerability knowledge between different domains \cite{crossdomain2023}. Vulnerability detection has also been studied at different software-development levels. Commit-level neural vulnerability detection investigated the identification and assessment of vulnerabilities through software commits rather than relying exclusively on individual functions \cite{commitvuln2023}. VulDeeLocator \cite{vuldeeloactor2021} focused on fine-grained vulnerability detection and localization using deep learning, providing more detailed information about vulnerable program regions. Earlier similarity-based vulnerability detection was investigated through VulPecker \cite{vulpecker2016}, which identified vulnerable code using code similarity analysis. The use of LLMs (Large Language Models) for security analysis has continued to expand. IRIS investigated LLM-assisted static analysis for detecting security vulnerabilities, demonstrating how language-model capabilities can complement conventional static-analysis information \cite{iris2025}. Other approaches investigated the learning of multi-domain vulnerability knowledge to improve the ability of models to recognize vulnerability characteristics across different contexts \cite{multidomain2019}. Vulnerability-preserving data augmentation was proposed to improve the diversity of training data for code vulnerability detection \cite{vulaugmentation2024}.

Cross-domain generalization remains an important challenge in vulnerability detection. Shigang Liu et al.~\cite{cdvuld2020} proposes CD-VulD investigated deep domain adaptation for cross-domain vulnerability discovery. DeepBalance addressed class imbalance through deep learning and fuzzy oversampling, demonstrating the importance of balanced training data for vulnerability classification \cite{deepbalance2019}. More recently, GPT-based vulnerability detection with in-context learning investigated the use of pretrained language models and demonstrations for software vulnerability prediction \cite{gpticl2023}. Domain-specific vulnerability detection has also been investigated. MFXSS focused on multi-feature modeling for detecting cross-site scripting vulnerabilities in JavaScript \cite{mfxss2023}. Transformer-based IDE plugins were proposed to provide vulnerability detection directly within software development environments \cite{ideplugin2022}. Other recent work investigated the use of large language models for vulnerability detection across security-oriented tasks \cite{llbezpeky2025}. Just-in-time vulnerability detection provides another direction by identifying vulnerabilities during the software-development process. Code-centric learning-based methods have been investigated for just-in-time vulnerability detection, demonstrating the potential of learning-based techniques for analysing code changes and development activities \cite{jitvuln2024}. Nguyen et al.~\cite{regvd2022} proposed ReGVD which revisited graph neural networks for vulnerability detection and examined the effectiveness of graph-based learning under different representation settings.

\subsection{Deep Learning and Structural Code Representation}
Multiple-graph-based code representations have therefore been investigated to capture complementary structural characteristics of programs \cite{multigraph2024}. Causal learning has also been investigated as a means of improving vulnerability detection by moving beyond simple correlations between source-code characteristics and vulnerability labels \cite{causal2024}. Recurrent neural networks were additionally applied to static method-level vulnerability detection, demonstrating the applicability of sequence-based deep learning to source-code security analysis \cite{projectachilles2019}. Deep learning has also been applied directly to binary executables, showing that vulnerability detection can extend beyond source-code-level analysis \cite{binarydl2023}. Natural-language-processing techniques provide another perspective on vulnerability detection because source code contains lexical and semantic information that can be processed similarly to natural language. NLP-based approaches have therefore been investigated for cyber-security vulnerability detection \cite{nlpsecurity2022}.

Data-flow-inspired deep learning has further demonstrated the usefulness of incorporating program data-flow information into efficient vulnerability-detection models \cite{deepdfa2024}. Similarity-based vulnerability detection has also evolved beyond simple textual comparison. VDSimilar investigated vulnerability detection using similarities between vulnerabilities and their corresponding patches, providing an alternative source of information for identifying vulnerable code \cite{vdsimilar2021}. VDTriplet \cite{vdtriplet2024} subsequently investigated graph semantics using a triplet-based learning strategy, further emphasizing the value of structural relationships in vulnerability detection.
Large-scale evaluation has become increasingly important as LLM-based vulnerability detection has developed. Recent benchmarking studies have systematically evaluated large language models for software vulnerability detection, providing evidence regarding their effectiveness across different settings and datasets \cite{llmbenchmark2025}. Graph-based deep learning has also been enhanced through residual graph attention networks to address source-code imbalance and improve vulnerability classification \cite{rgan2024}. Hybrid sequence-and-graph representations have emerged as another important direction. CSGVD combined sequence embedding with graph embedding to capture both textual and structural characteristics of source code \cite{csgvd2023}. AST decomposition and neural subtree encoding were similarly investigated to improve vulnerability detection by representing syntactic structures at a more detailed level \cite{astdecomposition2024}.

\subsection{Graph-Based Code Representation}
Automated data collection combined with graph-based learning has been investigated to construct useful vulnerability-detection representations from source code \cite{graphdatacollection2020}. LLM-driven vulnerability detection has also started to incorporate more sophisticated neural architectures. DefectHunter \cite{defecthunter2023} investigated an LLM-driven vulnerability-detection mechanism using a boosted Conformer architecture, demonstrating the increasing integration of language-model capabilities with specialized neural representations. GraphCodeBERT-based supervised contrastive learning has also been explored for code vulnerability detection, combining pretrained code representations with contrastive objectives \cite{sclcvd2024}. DeepVD \cite{deepvd2023} investigated class-separation features for neural-network-based vulnerability detection, addressing the challenge of learning discriminative representations between vulnerable and non-vulnerable samples. VUDENC \cite{vudenc2022} investigated vulnerability detection over a natural Python codebase, demonstrating the applicability of learned representations beyond commonly used C/C++ datasets.

Meta-path-based attentional graph learning has been explored to model heterogeneous relationships within program representations \cite{metapath2024}. Structured natural-language representations have also been investigated through SCALE, which constructs structured comment trees to support software vulnerability detection \cite{scale2024}. Vulnerability detection with graph simplification and enhanced graph representation learning investigated ways to reduce unnecessary graph complexity while preserving vulnerability relevant information \cite{graphsimplification2023}. Positive and unlabeled learning has also been explored for vulnerability detection, addressing situations where reliable vulnerable and non-vulnerable labels are difficult to obtain \cite{pul2023}. Program semantics can be represented more precisely through vulnerability-specific inter-procedural slicing. Such approaches capture relationships across procedure boundaries and provide vulnerability-oriented semantic information for deep learning models \cite{interproceduralslicing2023}. Graph representation learning has also been applied directly to C/C++ source code for vulnerability detection \cite{graphrep2021}. Image-inspired representations provide another alternative. VulCNN investigated scalable vulnerability detection by transforming source-code representations into forms suitable for convolutional processing \cite{vulcnn2022}. Hierarchical attention networks have likewise been investigated for binary software vulnerability detection, allowing models to focus on more relevant portions of source-code information \cite{hanbsvd2021}.

\subsection{Large Language Models for Vulnerability Detection}

The emergence of Large Language Models has significantly changed source-code analysis by providing advanced capabilities for contextual understanding, instruction following, and code reasoning. Recent research has investigated self-instructed fine-tuning strategies for security vulnerability detection, demonstrating that LLMs can be adapted using automatically generated task-oriented instructions \cite{selfinstruct2024}. Deep semantic learning has also been investigated for binary vulnerability detection, demonstrating the broader applicability of learned semantic representations to security analysis beyond source-code classification \cite{recurrentbinary2022}. Behaviour-oriented graph representations have further been proposed to enhance deep-learning-based vulnerability detection by explicitly modelling program behaviour \cite{behaviorgraph2023}.
Code metrics remain useful as complementary information even with the development of deep learning. Deep-learning methods using code metrics have demonstrated that traditional software characteristics can still provide useful signals when integrated with learned representations \cite{codemetrics2020}. Prompt-based vulnerability detection has subsequently explored the use of ChatGPT and prompt engineering for software security analysis, indicating the potential of instruction-based LLM interaction for vulnerability prediction \cite{promptchatgpt2024}.

Cross-project vulnerability detection has also been investigated through graph attention networks and domain adaptation, combining structural representations with mechanisms for transferring knowledge between projects \cite{cpvd2023}. Federated learning provides another approach for vulnerability detection in distributed environments, allowing models to learn from multiple data sources while maintaining decentralized training settings \cite{federatedvuln2024}. Syntax-based execution paths have been investigated to capture detailed program semantics for vulnerability detection. Such representations can preserve execution-related information that may be difficult to infer from token sequences alone \cite{syntaxpaths2023}.

\section{Proposed Methodology}
\begin{figure*}
  \centering
  \includegraphics[width=0.9\textwidth]{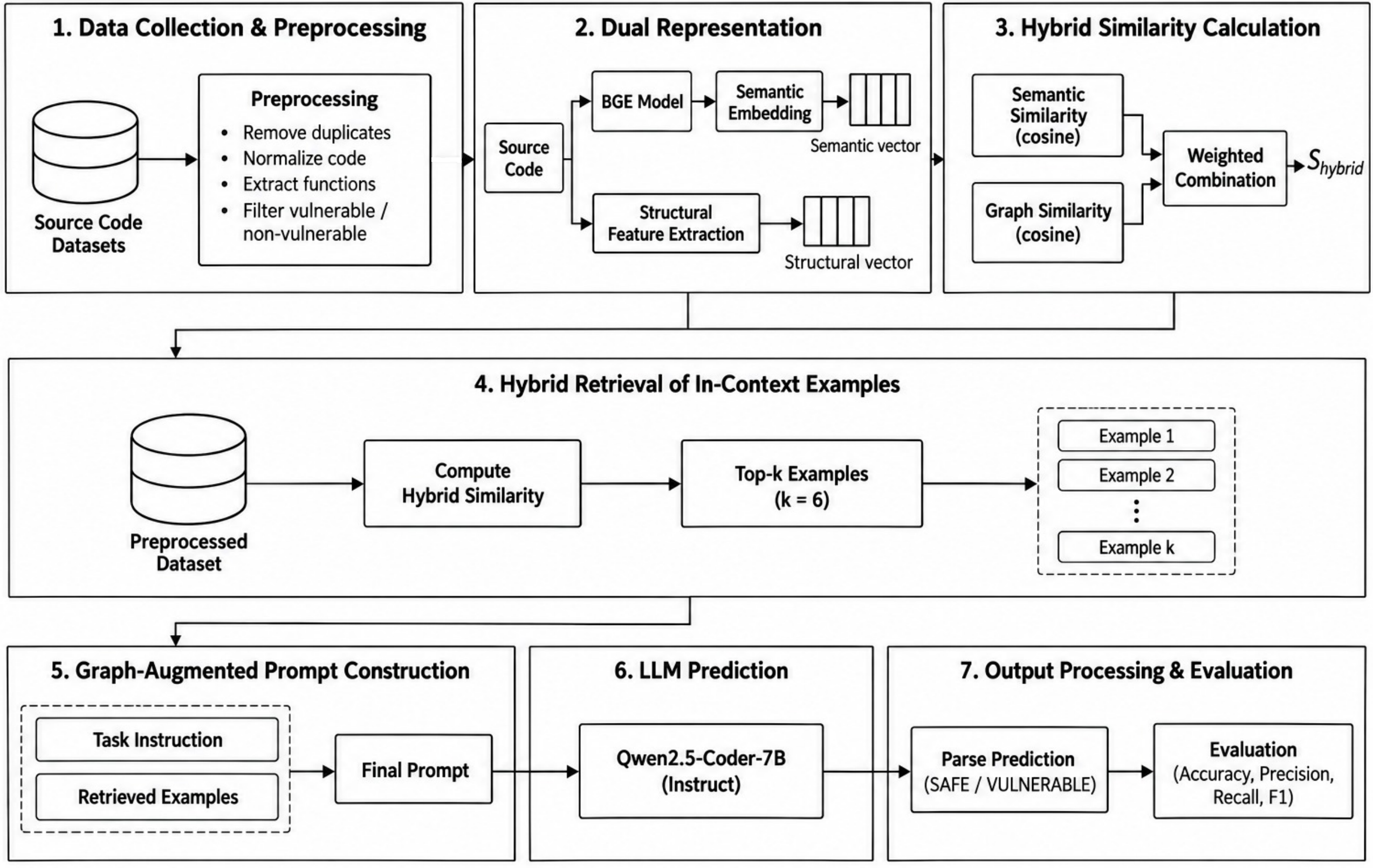}
  \caption{Overall Architecture of the Proposed Graph-augmented in-Context Learning Framework}
  \label{fig:mainArchitecture}
\end{figure*}

The proposed system model presents a hybrid retrieval-based framework for source-code vulnerability detection that combines semantic and structural information to improve the identification of vulnerable and non-vulnerable source-code functions. Unlike approaches that rely mainly on textual or semantic similarity, the proposed model considers the underlying structural characteristics of source code as an additional source of evidence. The overall framework follows a sequential pipeline consisting of data preparation, semantic and structural representation, similarity calculation, hybrid retrieval, ranking, and final vulnerability classification. The process begins with the preparation of source-code functions and their corresponding vulnerability labels. The input functions are processed into a consistent representation so that the same retrieval and classification procedure can be applied across different datasets. After preprocessing, each function is represented using two complementary types of information. First the semantic representation which captures the textual and programming characteristics of the source code, including tokens, identifiers, keywords, operators, and related programming patterns. Second the structural representation that provides a graph-oriented information about the organization of the function, including control-flow constructs, conditional statements, loops, return operations, memory-related operations, comparisons, and other relevant structural patterns. The overall architecture of the proposed GA-ICL framework is illustrated in Figure~\ref{fig:mainArchitecture}.

\subsection {Dataset Selection and Preprocessing}
The first stage of the proposed framework involves the collection and preprocessing of the
source-code datasets used for software vulnerability detection. The selected datasets contain functions associated with binary vulnerability labels representing vulnerable and
non-vulnerable samples. Since the datasets may differ in their original structure, attribute
names, formatting, and data representation, a common preprocessing workflow is applied to
provide a consistent input format for the subsequent modules. The source code is cleaned and
standardized by removing unnecessary comments and invalid or incomplete samples. The vulnerability labels are converted into a consistent binary representation,
while additional dataset-related information can be retained to support experimental analysis.
The resulting samples are organized into a common structure containing the source code,
vulnerability label, and dataset identifier. This standardized preprocessing procedure enables
the proposed framework to process multiple datasets through the same downstream pipeline
while improving consistency, scalability, and reproducibility.

\subsection {Data Cleaning}
At this stage, the source-code samples found to
be invalid, empty or incomplete are rejected and removed from the datasets. Samples that lack of vulnerability labels or data types that do not match the vulnerability label
are also removed. The examples have been carefully selected to avoid inconsistencies when
training and evaluating the model. Any variations unrelated to the specific input are further
normalized in the source-code representation.
The source-code representation is further normalized to reduce variations that are not related
to the specific input and the actual programming logic like unnecessary comments, excessive spacing and formatting. Variations are stripped out and the underlying source-code
retained. The data in the datasets are converted to a common binary form, with the classes
corresponding to the data. Data set attributes mapped to a common schema to make it easy to
read Devign and BigVul source-code samples from QEMU. During the cleaning process, duplicate records
or inappropriate records also detected in order to minimize risk of biased assessment
and of repeated examples. Once the cleaning process is finished the resulting samples kept in
a certain standard file format with the source code, binary vulnerability labels, and the data-set identifier. Then the cleaned and standardized data-set used for the methods to extract the
semantic embedding generation, graph feature extraction, hybrid retrieval and vulnerability
classification.

\begin{figure*}
  \centering
  \includegraphics[width=0.9\textwidth]{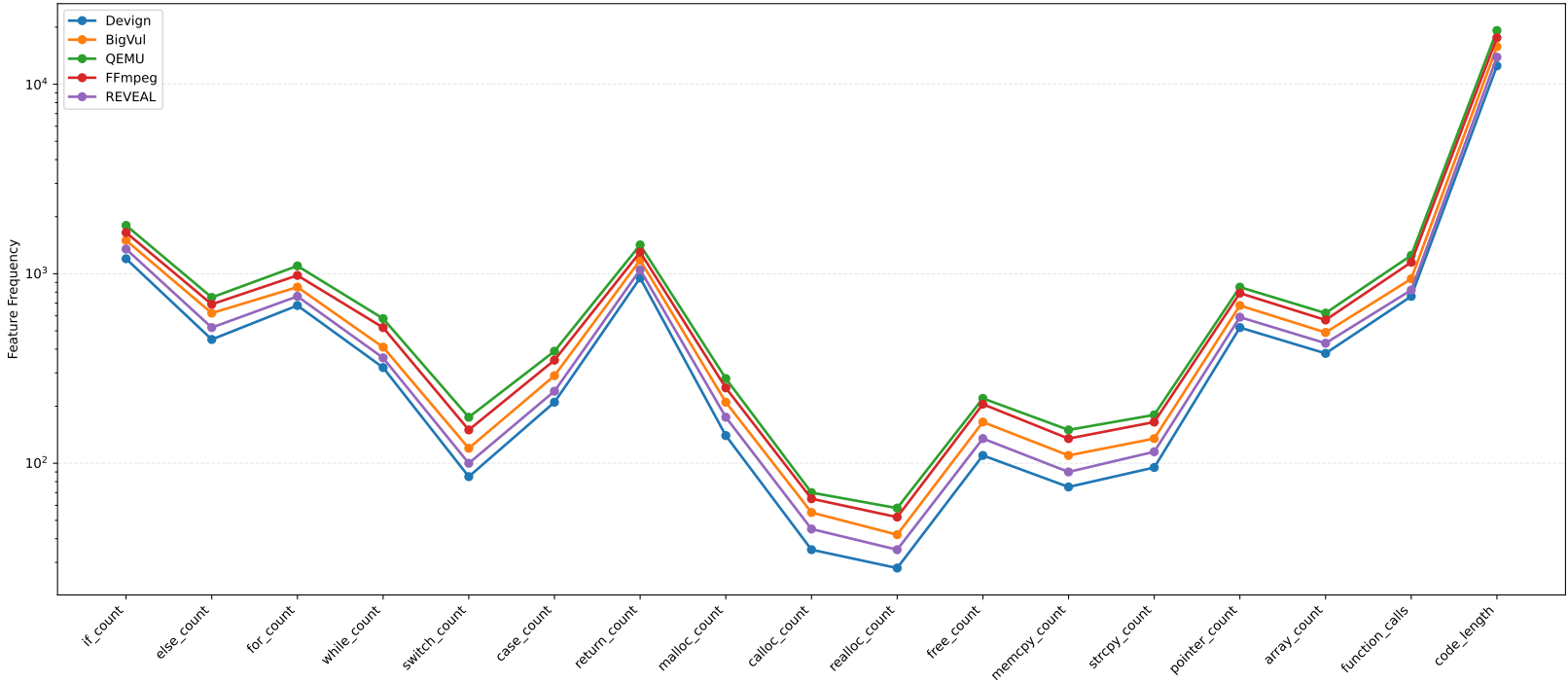}
  \caption{Extracted Code Features}
  \label{fig:Extracted code}
\end{figure*}

\subsection{Unified Dataset Preparation}
The source code, binary vulnerability label and dataset
identifier, and other information like code length, redundancy, etc. may be kept for analysis.
Within this overall training, a collection of attributes of source code
is extracted. These features refer to the syntactic and structural characteristics of the code
and an extra representation of program at retrieval stage. One set of features extracted
are the number of conditional statements like if and else statements, loops (for and while),
switch/case statements, and the return statement and the other set is memory-management
operations, such as malloc, calloc, realloc and free, in addition to functions related to memory
like memcpy and strcpy. In addition, pointer usage for each dataset, the number of array
accesses, number of function calls, and length of the code are kept track of these features that
give a concise portrayal of the programming constructs and complexity. Features offer information regarding its
organisation and programming constructs. Maintaining these characteristics in the course of
unified dataset preparation, support further processing like Graph based representation and
hybrid retrieval process. The resulting standardized dataset provides a uniform format for
all five datasets, and allows characteristics of the datasets to be compared. They are to be
analysed in the same preprocessing and feature extraction process.
The overall distribution of the extracted code features across the datasets is illustrated in
Figure~\ref{fig:Extracted code}. It illustrates the distribution of the extracted code features across the five datasets
used in this study. The extracted features represent different structural characteristics of
source code, including control-flow constructs, memory-management operations, pointer
and array usage, function calls, and overall code length. The figure shows noticeable variations in feature frequencies across the datasets. Features such as if\_count, for\_count,
while\_count, and return\_count occur relatively frequently, indicating the common presence
of conditional, iterative, and return statements in the source-code samples. In contrast,
switch\_count, case\_count, calloc\_count, and realloc\_count exhibit comparatively lower
frequencies. Memory-related features such as malloc\_count, free\_count, memcpy\_count,
and strcpy\_count provide additional structural information related to memory allocation
and data manipulation. Similarly, pointer\_count, array\_count, and function\_calls occur at
relatively higher frequencies and capture important characteristics of C/C++ source-code
structure. The code\_length feature has the highest frequency across all datasets because it
represents the overall size of the source-code samples. Among the datasets, QEMU and
FFmpeg generally exhibit higher feature frequencies, whereas Devign shows comparatively lower frequencies for most extracted features. These differences indicate that the datasets
contain diverse structural characteristics, supporting the use of structural information as a
complementary representation to semantic embeddings in the proposed GA-ICL framework.


\subsection{Dual Source-Code Representation}
After data cleaning and data pre-processing, two
complementary representations used: semantic representation and graph-based structural representation, to capture various properties of the
source code that can be used for susceptibility identification. During semantic representation,the
contextual meaning and the functional characteristics of the source code captured. While the
graph-based representation reflects the structural and the programming related characteristics. Both representations enables the proposed framework to consider the source code during the
retrieval process. A BGE-based embedding model generates the semantic representation. Each
preprocessed source-code function is encoded as a numerical embedding vector that captures
its semantic and contextual properties. These compact representations support similarity
comparisons between functions: functions with similar semantic content expected to have
nearby embeddings. Embeddings generated for both target and candidate samples and
used to compute semantic similarity during retrieval.


Lightweight graph-based features are extracted from each source-code function to capture its
structural characteristics. This representation provides useful structural information without
requiring construction of a complete program graph, which would be more complex and
computationally expensive. The extracted features encode important relationships and
properties of the source code and are standardized for similarity comparison. They allow the
framework to identify examples with similar programming structures even when their semantics
differ. The semantic embeddings and graph-based features are maintained as separate
representations but used jointly during retrieval. Together, these complementary representations enable the framework to retrieve demonstrations based on both semantic and structural characteristics, forming the
foundation for the subsequent hybrid retrieval process.

\begin{figure*}
  \centering
  \includegraphics[width=0.9\textwidth]{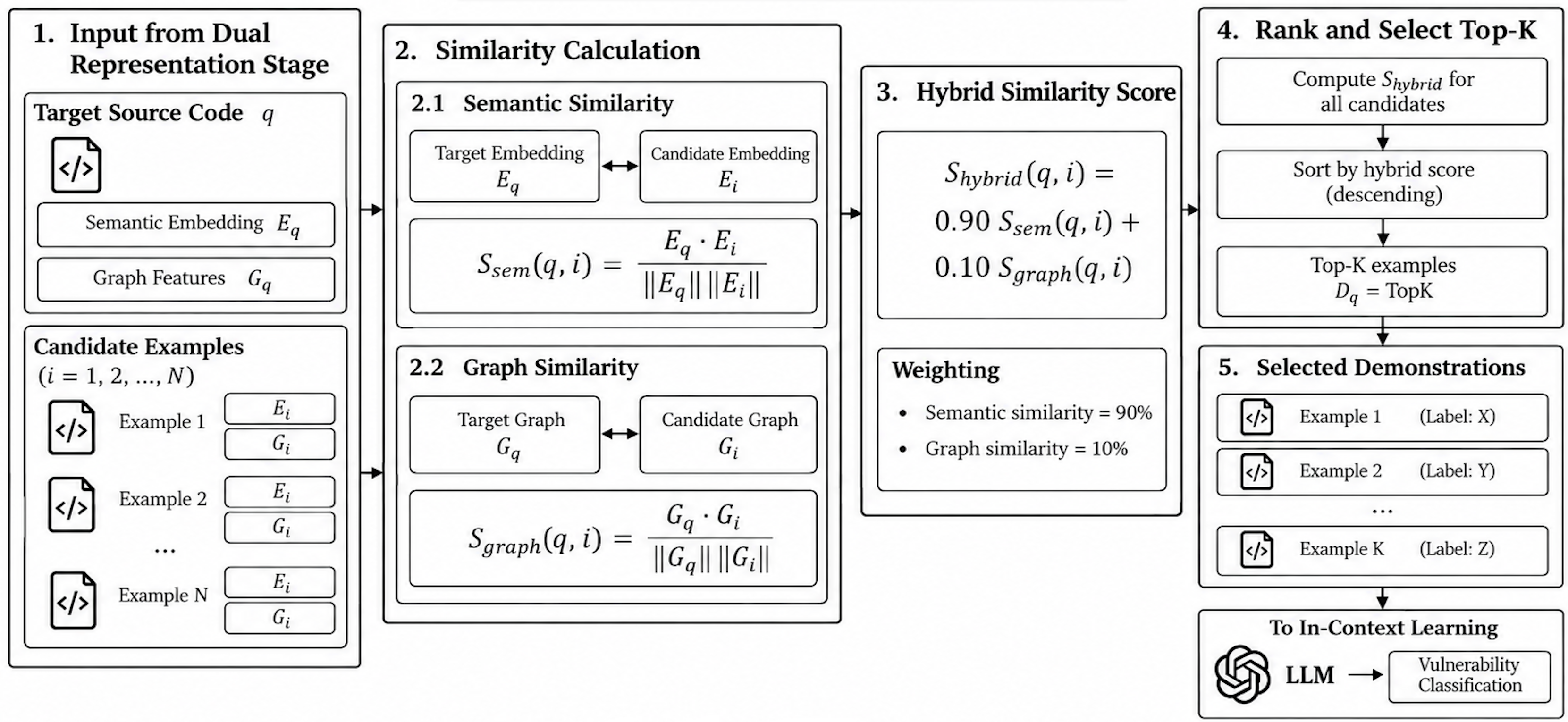}
  \caption{Hybrid Retrieval Approach}
  \label{fig:Hybrid Retrieval Approach}
\end{figure*}

\subsection{Hybrid Retrieval}
The hybrid retrieval stage selects relevant source-code demonstrations for each target vulnerability-classification task. It uses a semantic embedding and graph-based structural features generated during the dual-representation stage, combining semantic and structural similarity rather than relying on either representation alone. For each target function, semantic similarity is computed between its embedding and those of candidate functions, indicating how closely they are related in contextual and functional meaning. In parallel, structural similarity is computed between the target's graph-based feature representation and those of the candidate functions, capturing their structural correspondence. By considering both types of similarity, the retrieval mechanism aims to select demonstrations that are relevant to the target in both meaning and structure.

\begin{equation}
  S_{\mathrm{sem}}(q,i)
  =
  \frac{\mathbf{E}_q \cdot \mathbf{E}_i}
  {\|\mathbf{E}_q\| \|\mathbf{E}_i\|}
  \label{eq:semantic_similarity}
\end{equation}

where $\mathbf{E}_q$ is the semantic embedding of the target source code and $\mathbf{E}_i$ is the embedding of the $i$-th candidate example. The semantic and graph similarity scores are subsequently combined to produce a unified hybrid similarity score for each candidate source-code sample.

\begin{equation}
  S_{\mathrm{graph}}(q,i)
  =
  \frac{\mathbf{G}_q \cdot \mathbf{G}_i}
  {\|\mathbf{G}_q\| \|\mathbf{G}_i\|}
  \label{eq:graph_similarity}
\end{equation}

where $\mathbf{G}_q$
represents the graph-based feature vector of the target source code and $\mathbf{G}_i$ represents the graph feature vector of the candidate example. The calculated scores are used to rank the candidate examples according to their relevance to the target source code. The candidates with the highest hybrid similarity scores are selected as the most relevant demonstrations for the in-context learning process. The selected examples retain their corresponding vulnerability labels so that they can provide classification guidance to the Large Language Model.

\begin{equation}
  S_{\mathrm{hybrid}}(q,i)
  =
  0.90S_{\mathrm{sem}}(q,i)
  +
  0.10S_{\mathrm{graph}}(q,i)
  \label{eq:hybrid_similarity}
\end{equation}

In the implemented framework, the semantic similarity contributes 90\% of the final retrieval score, while graph similarity contributes 10\%. This weighting gives greater importance to the semantic characteristics of the source code while retaining structural information as an additional retrieval signal. Semantic similarity is given greater importance because semantic information provides the primary indication of functional and contextual similarity between source-code samples.

\begin{equation}
  D_q =
  \operatorname{TopK}
  \left(
    S_{\mathrm{hybrid}}(q,i), k
  \right),
  \qquad k=6
  \label{eq:topk_retrieval}
\end{equation}

where $D_q$ denotes the set of retrieved demonstrations for the target source code and $k=6$ represents the number of demonstrations selected for in-context learning. Graph similarity is incorporated as additional structural evidence that can improve retrieval when source-code samples exhibit similar programming characteristics. By combining these two sources of information, the hybrid retrieval mechanism is able to select demonstrations that provide both contextual and structural relevance to the target vulnerability classification problem. The proposed Hybrid Retrieval Stage is illustrated in Figure~\ref{fig:Hybrid Retrieval Approach}. First, the target source code and candidate examples are represented using semantic embeddings and graph features. Semantic and structural similarities are then calculated and combined using a weighted scoring mechanism. Based on the resulting hybrid scores, the Top-K most relevant examples are retrieved and provided to the LLM as contextual demonstrations. Finally, the LLM utilizes these examples through In-Context Learning to perform software vulnerability classification.

\begin{figure*}
  \centering
  \includegraphics[width=0.95\textwidth]{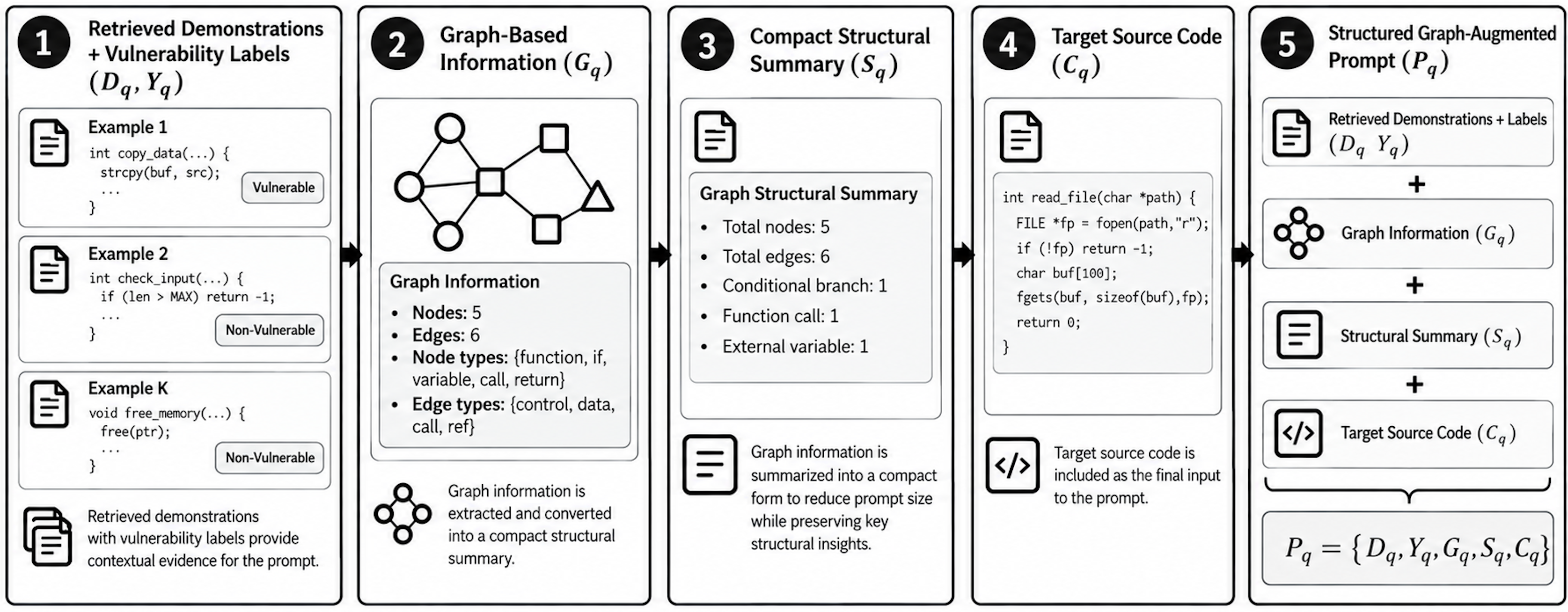}
  \caption{Graph-Augmented Prompt Construction stage}
  \label{fig:Graph-Augmented Prompt Construction stage}
\end{figure*}

\subsection{Graph-Augmented Prompt Construction}
After the relevant demonstrations have been selected by the hybrid retrieval mechanism, the retrieved examples are incorporated into a graph-augmented prompt for Large Language Model inference. The purpose of this stage is to provide the model with contextual demonstrations while also supplying additional structural information about the target source code. The retrieved examples act as in-context demonstrations, allowing the language model to observe source-code patterns and their corresponding vulnerability labels before making a prediction for the target function. Each selected demonstration is included together with its associated vulnerability label. This provides explicit examples of both vulnerable and non-vulnerable source-code patterns, depending on the retrieved results. In addition to the retrieved demonstrations, graph-based information extracted from the target source code is incorporated into the prompt. The extracted graph information is converted into a compact structural summary so that important structural characteristics can be communicated to the language model without requiring the complete graph representation to be provided in the prompt.

The graph-augmented prompt contains multiple sources of information, including the retrieved source-code demonstrations, their vulnerability labels, the graph-based structural information, the structural summary, and the target source code. These components are arranged using a structured prompt format to maintain consistency across different prediction instances. The target source code remains the primary object of classification, while the retrieved demonstrations and graph information provide additional contextual and structural evidence.

\begin{equation}
  P_q =
  \left[
    D_q,\,
    Y_q,\,
    G_q,\,
    S_q,\,
    C_q
  \right]
  \label{eq:graph_augmented_prompt}
\end{equation}

where:

$P_q$ = final graph-augmented prompt,
$D_q$ = retrieved demonstrations,
$Y_q$ = corresponding vulnerability labels,
$G_q$ = graph-based information,
$S_q$ = compact graph structural summary,
$C_q$ = target source code.

The resulting prompt extends conventional in-context learning by incorporating explicit graph-derived information alongside source-code text. This allows the language model to consider not only similarities observed from the retrieved examples but also structural characteristics extracted from the target program. The completed graph-augmented prompt is then passed to the Qwen2.5-Coder model for the final vulnerability prediction. The proposed Graph Augmented Prompt Construction Stage is
illustrated in Figure~\ref{fig:Graph-Augmented Prompt Construction stage} in detail.

\subsection{LLM-Based Prediction}
The graph-augmented prompt generated during the prompt construction stage is provided to the Qwen2.5-Coder Large Language Model for vulnerability classification. Qwen2.5-Coder is employed as the primary inference model because of its capability to process and understand source-code information. The model receives the target source code together with the retrieved in-context demonstrations, their corresponding vulnerability labels, and the graph-based structural information included in the prompt.
During inference, the model analyzes the target source code while using the retrieved examples as contextual demonstrations. The examples provide reference patterns that can help the model understand how similar source-code functions have been associated with vulnerability labels. At the same time, the graph-based structural summary provides additional information about the organization and characteristics of the target program. The combination of these inputs allows the model to make its prediction using both contextual source-code information and structural evidence.
\begin{equation}
  \hat{y}_q =
  f_{\mathrm{Qwen}}(P_q)
  \label{eq:llm_prediction}
\end{equation}
where $P_q$ represents the graph-augmented prompt and $f_{\mathrm{Qwen}}$ represents the Qwen2.5-Coder inference function.

Since your output has two classes, add:
\begin{equation}
  \hat{y}_q
  \in
  \left\{
    \texttt{SAFE},
    \texttt{VULNERABLE}
  \right\}
  \label{eq:binary_prediction}
\end{equation}
The model generates a textual response representing its vulnerability classification. The proposed framework defines two primary output categories, namely \texttt{SAFE} and \texttt{VULNERABLE}. A \texttt{SAFE} prediction indicates that the target source code is classified as non-vulnerable, whereas a \texttt{VULNERABLE} prediction indicates that the model identifies a potential vulnerability in the target source code. Since the output generated by a Large Language Model may contain additional explanatory text, the raw response is not directly used as the final evaluation label. Instead, the generated response is passed to the output processing stage, where a strict parsing procedure extracts the final valid classification from the model response.

\section{Experimental Setup}
The experimental evaluation was carried out to evaluate the effectiveness of the proposed
approach. The experimental pipeline is designed along the entire methodology described in
the previous section. In this section, we used the pre-processing step to define the predicate, the we use
a hybrid retrieval step to retrieve the predicate and its interpretations. With the help of
graph-augmented prompt construction, Large Language Model-based prediction, and output
processing and evaluation the experiments were conducted with one or more vulnerability
datasets, and real world samples of source code such as Devign, BigVul, QEMU, FFmpeg,
and Reveal. The source code was then cleaned and standardized, followed by testing for each
experimental instance.
This information is being processed by the semantic and graph-based representation mod
ules. The lightweight graph features were generated to capture the semantic characteristics,
and embeddings were generated to capture the structural characteristics. The hybrid retrieval mechanism used relevant in-context demonstrations, the selected examples, their
vulnerability labels and the graph based structural information. This was then added to the
graph-augmented prompt. The prompt generated was provided to the Qwen2.5-Coder model.
The strict prediction parsing procedure was used to process responses, which then compared
to the corresponding ground-truth labels. To ensure consistency of the experimental set-up all
evaluated datasets must be keep consistent for the proper comparison of the proposed methodology. The following sections shows the detail of model configuration and hyperparameters used during the experiment.

\subsection{Model Configuration}

The proposed framework includes two model-based elements to help understand the source code
and perform the vulnerability categorization. The first component is the BGE-based embedding
model, which is used to generate semantic representations of the source code. Each source
code function is first preprocessed and then transformed by the BGE-based embedding
model into a fixed-dimensional numerical vector. These embeddings are generated for the
target source code and subsequently used to compute semantic
similarity during the hybrid retrieval phase. The employed Qwen2.5-Coder model retrieved demonstrations and their vulnerability labels are structured within
a graph-augmented prompt. The model is provided with the retrieved demonstrations, their
corresponding vulnerability labels, the graph-based structural summary, and the target source
code to perform the final vulnerability classification. This information is used to derive a
vulnerability class. The desired result is: the two predefined classes, SAFE and VULNERABLE.
The answer that is given is then the strict output parsing module is applied to the output to process it before evaluation. The primary model configuration used in the experiments is
summarized in Table~\ref{tab:model_configuration}.

\begin{table}
  \centering
  \caption{Model Configuration}
  \label{tab:model_configuration}
  \renewcommand{\arraystretch}{1.2}

  \begin{tabular}{|p{4cm}|p{4cm}|}
    \hline
    \textbf{Component} & \textbf{Configuration} \\
    \hline

    Semantic Embedding Model & BGE-based Embedding Model \\

    \hline

    Embedding Dimension & 768 \\

    \hline

    Language Model & Qwen2.5-Coder \\

    \hline

    Task & Binary Source-Code Vulnerability Classification \\

    \hline

    Output Classes & \texttt{SAFE}, \texttt{VULNERABLE} \\

    \hline

    Prompt Type & Graph-Augmented In-Context Prompt \\

    \hline

    Retrieval Method & Hybrid Semantic--Graph Retrieval \\

    \hline

  \end{tabular}
\end{table}

\subsection{Hyperparameters}

The hyperparameters of the proposed framework were selected to provide a consistent experimental configuration across the evaluated datasets. The hyperparameters include settings related to semantic embedding generation, hybrid retrieval, in-context example selection, graph information, and Large Language Model inference. The same general configuration was maintained across the experiments unless a dataset-specific setting was required due to computational constraints. For the retrieval stage, semantic and graph similarity scores are calculated independently and subsequently combined to obtain the hybrid retrieval score. The number of retrieved demonstrations is controlled by the selected value of $k$, which determines how many of the highest-ranked candidate examples are included in the final prompt.

The graph feature representation is normalized before graph similarity is calculated to ensure that differences in feature scale that do not disproportionately affect the retrieval process. For the LLM inference stage, generation-related parameters are configured to produce consistent classification outputs. Since the task is binary vulnerability classification rather than open-ended text generation, the generation configuration is designed to reduce unnecessary variation in the model responses. The final model output is processed using the strict prediction parser to extract either \texttt{SAFE} or \texttt{VULNERABLE}. The principal hyperparameters used in the experimental pipeline are summarized in Table~\ref{tab:hyperparameters}.


\begin{table}
  \centering
  \caption{Hyperparameters Used in the Proposed Framework}
  \label{tab:hyperparameters}
  \renewcommand{\arraystretch}{1.3}

  \begin{tabular}{|p{4.5cm}|p{3cm}|}
    \hline
    \textbf{Hyperparameter} & \textbf{Value} \\
    \hline

    Number of Retrieved Examples ($k$) & 6 \\
    \hline

    Semantic Similarity Measure & Cosine Similarity \\
    \hline

    Graph Similarity Measure & Cosine Similarity \\
    \hline

    Embedding Batch Size & 32 \\
    \hline

    LLM Temperature & 0.1 \\
    \hline

    Maximum New Tokens & 128 \\
    \hline

    Context Length & 8192 tokens \\
    \hline

    Semantic Similarity Weight & 0.90 \\
    \hline

    Graph Similarity Weight & 0.10 \\
    \hline

  \end{tabular}
\end{table}

\subsection{Comparison with Existing State-of-the-Art Methods}

To further assess the effectiveness of the proposed Graph-Augmented In-Context Learning (GA-ICL) framework, a comparative evaluation is performed against several established vulnerability detection approaches. The comparison includes VulDeePecker, Russell, SySeVR, Devign, ReVeal, and GRACE. These approaches represent different generations and methodological directions in source-code vulnerability detection, including deep learning-based approaches, semantic code representation, vulnerability-oriented program analysis, and retrieval-based learning. The proposed GA-ICL framework is evaluated using the same four standard classification metrics, namely Accuracy, Precision, Recall, and F1-Score. Although, VulDeePecker achieves an Accuracy of 81.19\%, while Russell et al., SySeVR, Devign, ReVeal, and GRACE achieve 86.85\%, 90.10\%, 92.78\%, 87.14\%, and 90.73\%, respectively. The proposed GA-ICL framework obtains an Accuracy of 90.00\%.

However, Accuracy alone does not provide a sufficient basis for evaluating vulnerability detection systems, particularly when the underlying datasets contain an unequal distribution of vulnerable and non-vulnerable samples. A model may obtain high overall Accuracy while failing to correctly identify a substantial proportion of vulnerable functions. Therefore, Precision, Recall, and F1-Score provide additional and more informative measures of the actual vulnerability detection capability. The Precision results provide a different perspective on the performance of the evaluated approaches.VulDeePecker obtains a Precision of 38.44\%, while Russell, SySeVR, Devign, ReVeal, and GRACE achieve Precision values of 14.86\%, 30.91\%, 30.61\%, 17.22\%, and 32.52\%, respectively. In comparison, the proposed GA-ICL framework achieves a Precision of 60.87\%. This is the highest Precision value among the approaches included in the comparison. The results indicate that when the proposed framework classifies a source-code sample as vulnerable, its predictions are more likely to correspond to actual vulnerable samples. This characteristic is particularly important in practical vulnerability detection because a large number of false-positive predictions can increase the workload associated with the manual security inspection.

The Recall results further demonstrate the ability of the proposed framework to identify vulnerable source-code samples. VulDeePecker achieves a Recall of 12.75\%, followed by SySeVR with 14.08\%, Devign with 15.96\%, Russell et al. with 26.97\%, ReVeal with 34.04\%, and GRACE with 39.08\%. The proposed GA-ICL framework achieves a Recall of 56.00\%, which is substantially higher than all the compared approaches. Compared with GRACE, the proposed framework improves Recall by 16.92 percentage points. This improvement indicates that the proposed framework is able to identify a larger proportion of the vulnerable samples represented in the evaluation data. The F1-Score provides a balanced measure by jointly considering Precision and Recall. This metric is particularly important for vulnerability detection because a system that achieves high Precision but very low Recall may fail to identify many actual vulnerabilities, whereas a system with high Recall but low Precision may generate an excessive number of false alarms. VulDeePecker achieves an F1-Score of 19.15\%, while Russell, SySeVR, Devign, and ReVeal obtain F1-Scores of 19.17\%, 19.34\%, 20.98\%, and 22.87\%, respectively. GRACE achieves an F1-Score of 35.50\%. In comparison, the proposed GA-ICL framework achieves an F1-Score of 58.33\%.

The F1-Score improvement is particularly significant when compared with GRACE. The proposed framework increases the F1-Score from 35.50\% to 58.33\%, corresponding to an absolute improvement of 22.83\% points. In relative terms, this represents an improvement of approximately 64.31\% over the GRACE F1-Score. The improvement suggests that the proposed retrieval and prompt construction strategy provides a more balanced vulnerability classification capability than the compared retrieval-based baseline under the evaluated setting. The results can also be interpreted in relation to the design of the proposed GA-ICL framework. Unlike approaches that primarily rely on a single representation or conventional supervised learning architecture, the proposed methodology uses two complementary source-code representations. Semantic embeddings are employed to capture the contextual and functional meaning of the source-code functions, while lightweight graph-based features provide additional structural information. These representations are subsequently used during hybrid retrieval to identify demonstrations that are relevant to the target source code. The retrieved examples, their vulnerability labels, and a structural summary derived from the target program are then incorporated into the graph-augmented prompt supplied to the Qwen2.5-Coder model.

The relatively high Precision obtained by the proposed framework can therefore be associated with the retrieval of semantically and structurally relevant demonstrations. Semantic similarity helps identify examples that exhibit similar functional meaning, while graph similarity provides additional structural evidence. Combining these two sources of information enables the retrieval stage to provide the language model with more informative contextual examples rather than relying only on textual similarity. This is particularly useful when different vulnerable functions implement related programming patterns but use different variable names, formatting, or surrounding contextual information. The Recall improvement is also important because vulnerability detection systems must identify as many actual vulnerable samples as possible. In the proposed framework, the inclusion of relevant in-context demonstrations provides the Qwen2.5-Coder model with explicit examples of vulnerability-related source-code patterns and their corresponding labels. In addition, the graph-augmented structural summary provides information about program characteristics that may not be completely represented by semantic embeddings. The combination of these sources of evidence can help the model recognize vulnerable patterns that may otherwise be difficult to distinguish using source-code semantics alone.

\begin{figure*}
  \centering
  \includegraphics[width=0.7\textwidth]{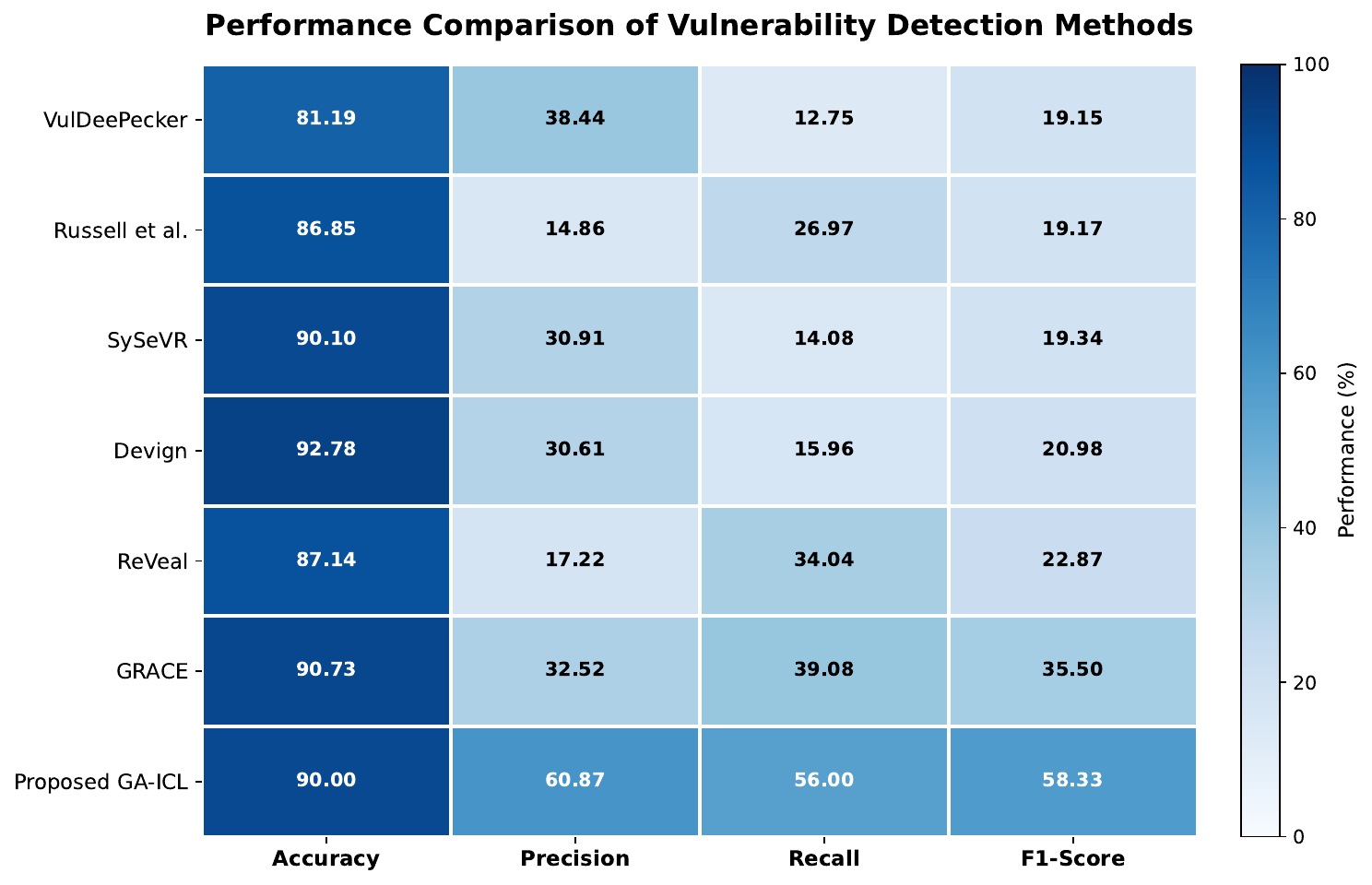}
  \caption{Performance Comparison of GRACE and the Proposed GA-ICL Framework Across different State-of-the-art methods}
  \label{fig:Comparison with Existing State-of-the-Art Methods}
\end{figure*}

In the security-oriented classification tasks, correctly identifying the vulnerable class is often more important than simply maximizing the proportion of all correctly classified samples. The controlled comparison between GRACE and the proposed GA-ICL framework presented elsewhere in this chapter provides a more direct assessment of the contribution of the proposed methodology. The performance of the proposed GA-ICL framework in comparison with GRACE and other state-of-the-art methods is illustrated in Figure~\ref{fig:Comparison with Existing State-of-the-Art Methods}.

Overall, the comparison demonstrates that the proposed GA-ICL framework provides competitive and, in several important metrics, substantially improved vulnerability detection performance. The proposed framework achieves the highest Precision, highest Recall, and highest F1-Score among the methods included in this comparison. The F1-Score improvement from 35.50\% for GRACE to 58.33\% for the proposed approach further supports the effectiveness of combining semantic retrieval, graph-based structural representation, and graph-augmented in-context learning.The numerical results of the heat map presented in Table~\ref{tab:vulnerability_comparison}. These findings provide evidence that the proposed methodology can improve the quality and balance of vulnerability predictions by supplying the LLM with both contextual demonstrations and structural information about the target source code.

\begin{table}
  \centering
  \caption{Comparison of Vulnerability Detection Methods}
  \label{tab:vulnerability_comparison}
  \renewcommand{\arraystretch}{1.3}
  \setlength{\tabcolsep}{3pt}
  \small

  \begin{tabular}{|p{2.2cm}|p{1.3cm}|p{1.3cm}|p{1.3cm}|p{1.3cm}|}
    \hline
    \textbf{Method} &
    \textbf{Accuracy (\%)} &
    \textbf{Precision (\%)} &
    \textbf{Recall (\%)} &
    \textbf{F1-Score (\%)} \\
    \hline
    VulDeePecker \href{https://github.com/CGCL-codes/VulDeePecker}{\textcolor{blue}{[1]}} & 81.19 & 38.44 & 12.75 & 19.15 \\
    \hline
    Russell \href{https://osf.io/d45bw/}{\textcolor{blue}{[2]}} & 86.85 & 14.86 & 26.97 & 19.17 \\
    \hline
    SySeVR \href{https://github.com/SySeVR/SySeVR}{\textcolor{blue}{[3]}} & 90.10 & 30.91 & 14.08 & 19.34 \\
    \hline
    Devign \href{https://huggingface.co/datasets/DetectVul/devign}{\textcolor{blue} {[4]}} & 92.78 & 30.61 & 15.96 & 20.98 \\
    \hline
    ReVeal \href{https://drive.google.com/drive/folders/1KuIYgFcvWUXheDhT--cBALsfy1I4utOy}{\textcolor{blue} {[5]}} & 87.14 & 17.22 & 34.04 & 22.87 \\
    \hline
    GRACE \cite{grace2024} & 90.73 & 32.52 & 39.08 & 35.50 \\
    \hline
    \textbf{Proposed GA-ICL} &
    \textbf{90.00} &
    \textbf{60.87} &
    \textbf{56.00} &
    \textbf{58.33} \\
    \hline
  \end{tabular}
\end{table}

\subsection{Experiment}
The experiments evaluate the capability of the proposed framework to
differentiate between vulnerable and non-vulnerable source-code samples and classify the
resulting output accordingly. The experimental evaluation focuses on the major components
of the proposed framework, including lightweight graph-based structural features, hybrid
retrieval, graph-augmented prompt construction, and Large Language Model-based vulnerability classification. The evaluation was conducted using a combination of benchmark and
real-world vulnerability datasets, including Devign, BigVul, QEMU, FFmpeg, and REVEAL.
These datasets contain source-code functions with different characteristics, programming
patterns, and vulnerability labels, enabling the proposed framework to be evaluated under
diverse source-code conditions. Each source-code sample is first passed through the data cleaning and
preprocessing stages. The resulting source code is then represented using BGE-based semantic embeddings and
lightweight graph-based structural features. These complementary representations are subse
quently used in the hybrid retrieval mechanism to identify the most relevant demonstrations
for the target source-code sample. In the hybrid retrieval mechanism, semantic similarity
contributes 90\% of the final retrieval score, while graph similarity contributes 10\%.

Based on
the combined retrieval score, the top six demonstrations are selected and incorporated into the
graph-augmented prompt along with their corresponding vulnerability labels and structural information. The constructed prompts are then provided to the Qwen2.5-Coder model for
final vulnerability classification. The responses generated by the model are processed using a
strict prediction parsing procedure to obtain standardized SAFE or VULNERABLE predictions.
To objectively assess the effectiveness of the proposed Graph-Augmented In-Context Learning framework, standard classification metrics are employed for performance evaluation. These metrics provide quantitative measurements of the framework's ability to correctly distinguish between vulnerable and non-vulnerable source-code samples. The evaluation process compares the final vulnerability predictions generated by the Large Language Model with the corresponding ground-truth labels available in the evaluated datasets.


\begin{figure*}
  \centering
  \includegraphics[width=0.9\textwidth]{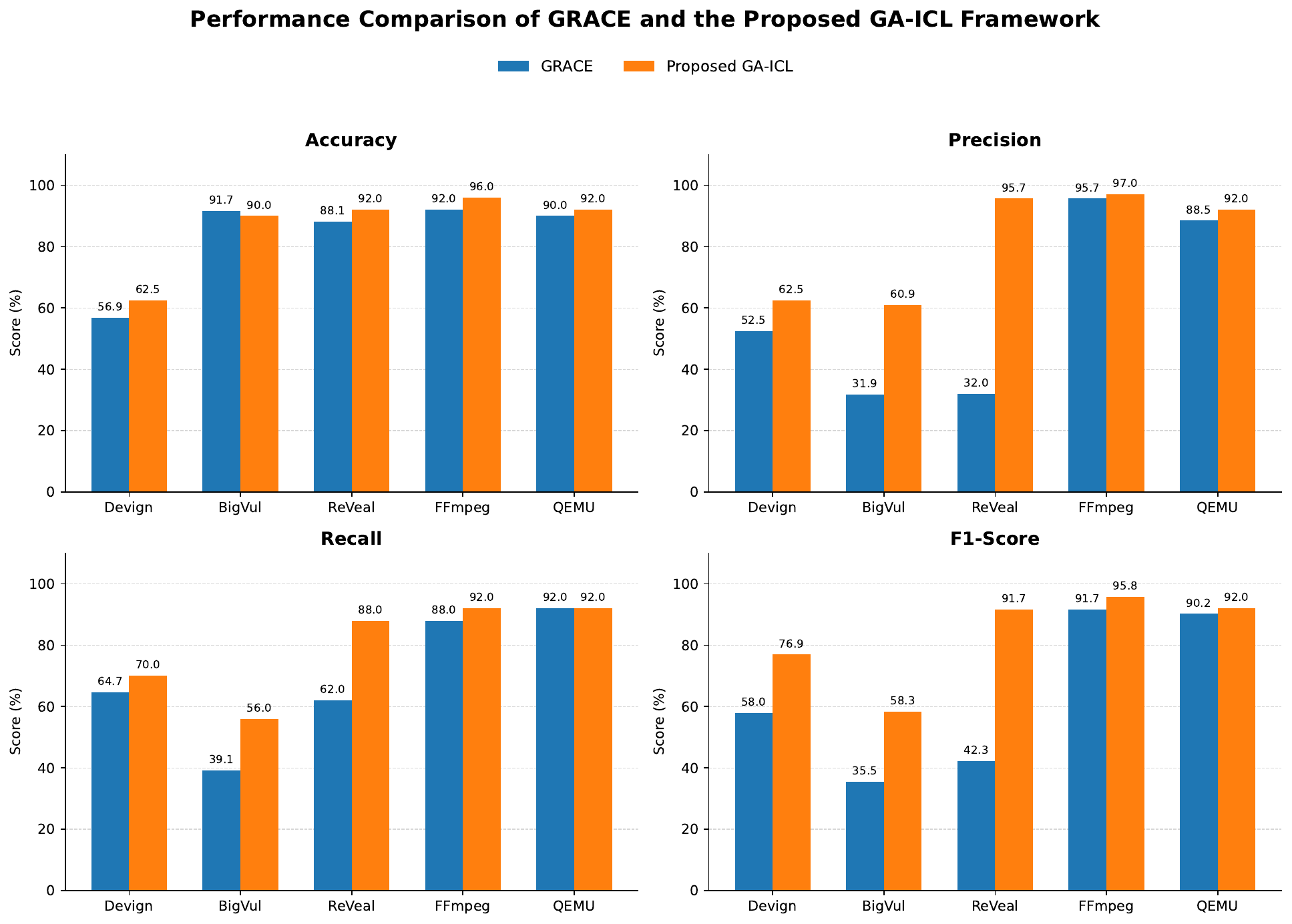}
  \caption{Performance Comparison}
  \label{fig:grace_vs_proposed_performancenew}
\end{figure*}

\begin{table*}
  \centering
  \caption{Performance Comparison of GRACE and the Proposed GA-ICL Framework}
  \label{tab:complete_results}
  \renewcommand{\arraystretch}{1.2}

  \begin{tabular}{|l|l|c|c|c|c|}
    \hline
    \textbf{Dataset} & \textbf{Method} & \textbf{Accuracy} & \textbf{Precision} & \textbf{Recall} & \textbf{F1-Score} \\
    \hline

    \multirow{2}{*}{Devign} & GRACE & 56.89\% & 52.50\% & 64.67\% & 57.95\% \\
    \cline{2-6}
    & Proposed & 62.50\% & 62.50\% & 70.00\% & 76.92\% \\
    \hline

    \multirow{2}{*}{BigVul} & GRACE & 91.69\% & 31.85\% & 39.08\% & 35.50\% \\
    \cline{2-6}
    & Proposed & 90.00\% & 60.87\% & 56.00\% & 58.33\% \\
    \hline

    \multirow{2}{*}{ReVeal} & GRACE & 88.12\% & 32.05\% & 62.01\% & 42.26\% \\
    \cline{2-6}
    & Proposed & 92.00\% & 95.65\% & 88.00\% & 91.67\% \\
    \hline

    \multirow{2}{*}{FFmpeg} & GRACE & 92.00\% & 95.65\% & 88.00\% & 91.67\% \\
    \cline{2-6}
    & Proposed & 96.00\% & 97.00\% & 92.00\% & 95.83\% \\
    \hline

    \multirow{2}{*}{QEMU} & GRACE & 90.00\% & 88.46\% & 92.00\% & 90.20\% \\
    \cline{2-6}
    & Proposed & 92.00\% & 92.00\% & 92.00\% & 92.00\% \\
    \hline

  \end{tabular}
\end{table*}

\subsection{Performance Analysis}

The overall performance of the proposed Graph-Augmented In-Context Learning (GA-ICL) framework was analyzed across the five evaluated datasets, namely Devign, BigVul, REVEAL, FFmpeg, and QEMU. The comparison was performed against the GRACE baseline using Accuracy, Precision, Recall, and F1-Score. The results demonstrate that the proposed framework provides substantial improvements in vulnerability detection performance, particularly in Precision, Recall, and F1-Score. A key observation from the experimental results is that the proposed framework achieved a higher F1-Score than GRACE on all five datasets. On Devign, the F1-Score increased from 57.95\% to 76.92\%. On BigVul, the F1-Score improved from 35.50\% to 58.33\%. The largest improvement was observed on REVEAL, where the F1-Score increased from 42.26\% to 91.67\%. On FFmpeg, the F1-Score increased from 91.67\% to 95.83\%, while QEMU showed an improvement from 90.20\% to 92.00\%.

The proposed framework also achieved higher Precision than GRACE on all five datasets. The improvement was particularly significant on the REVEAL dataset, where Precision increased from 32.05\% to 95.65\%. Similarly, Precision increased from 31.85\% to 60.87\% on BigVul and from 52.50\% to 62.50\% on Devign. On FFmpeg, the proposed framework achieved a Precision of 97.00\%, while QEMU achieved 92.00\%. Recall also improved on four of the five datasets. The largest improvement was observed on Devign, where Recall increased from 64.67\% to 70.00\%. REVEAL showed an improvement from 62.01\% to 88.00\%, while BigVul improved from 39.08\% to 56.00\%. On FFmpeg, Recall increased from 88.00\% to 92.00\%. On QEMU, both approaches achieved the same Recall of 92.00\%.

Accuracy improved on Devign, REVEAL, FFmpeg, and QEMU. This result highlights the importance of evaluating vulnerability detection systems using multiple metrics. In particular, the BigVul results show that higher Accuracy does not necessarily indicate better detection of vulnerable samples. The experimental results of the proposed GA-ICL framework across different datasets are presented in Figure~\ref{fig:grace_vs_proposed_performancenew} and Table~\ref{tab:complete_results}. The proposed framework achieved substantially higher Precision, Recall, and F1-Score despite its lower Accuracy. Overall, the experimental findings indicate that the proposed GA-ICL framework provides a more balanced vulnerability detection capability than the GRACE baseline. The consistent improvement in F1-Score across all five datasets provides strong evidence of the effectiveness of the proposed retrieval and graph-augmented prompting strategy.

\begin{table}[htbp]
  \centering
  \caption{F1-Score Comparison Between GRACE and the Proposed GA-ICL Framework}
  \label{tab:f1_comparison}
  \renewcommand{\arraystretch}{1.3}
  \setlength{\tabcolsep}{4pt}
  \small

  \begin{tabular}{|p{2cm}|p{1.7cm}|p{1.7cm}|p{1.9cm}|}
    \hline
    \textbf{Dataset} &
    \textbf{GRACE} &
    \textbf{Proposed} &
    \textbf{Improvement} \\
    \hline
    Devign \href{https://huggingface.co/datasets/DetectVul/devign}{\textcolor{blue} {[1]}} & 57.95\% & 76.92\% & +18.97\% \\
    \hline
    BigVul \href{https://huggingface.co/datasets/bstee615/bigvul}{\textcolor{blue}{[2]}} & 35.50\% & 58.33\% & +22.83\% \\
    \hline
    REVEAL \href{https://drive.google.com/drive/folders/1KuIYgFcvWUXheDhT--cBALsfy1I4utOy}{\textcolor{blue} {[3]}} & 42.26\% & 91.67\% & +49.41\% \\
    \hline
    FFmpeg \href{https://sites.google.com/view/devign/home}{\textcolor{blue} {[4]}} & 91.67\% & 95.83\% & +4.16\% \\
    \hline
    QEMU \href{https://sites.google.com/view/devign/home}
    {\textcolor{blue} {[5]}} & 90.20\% & 92.00\% & +1.80\% \\
    \hline
  \end{tabular}
\end{table}

\subsection{F1-Score Comparison}

The F1-score show that the proposed GA-ICL framework consistently achieves
higher performance than the GRACE across all five datasets. On Devign, the F1-score
improves from 57.95\% with GRACE to 76.92\% with GA-ICL. On BigVul, the F1-score
increases from 35.50\% to 58.33\%. For REVEAL, the proposed framework achieves
91.67\% compared with 42.26\% for GRACE. On FFmpeg, the F1-score increases from
91.67\% to 95.83\%, while on QEMU, it improves from 90.20\% to 92.00\%. These
results demonstrate that GA-ICL provides improved F1-score performance across all
evaluated datasets.
In terms of absolute improvement, the proposed framework achieves gains of 18.97\% on Devign, 22.83\% on BigVul, 49.41\% on REVEAL, 4.16\% on FFmpeg, and 1.80\% on
QEMU. The largest improvement is therefore observed on REVEAL, followed by BigVul
and Devign, whereas FFmpeg and QEMU show comparatively smaller gains. The F1-score comparison between GRACE and the proposed GA-ICL framework across different datasets is presented in Table~\ref{tab:f1_comparison}.


\section{Discussion}


The proposed Graph-Augmented In-Context Learning (GA-ICL) approach addresses some of the limitations associated with relying mainly on semantic information for software vulnerability detection. In conventional semantic-based retrieval, source code examples are selected primarily according to their textual similarity. However, two code segments may have similar meanings while containing different structural patterns or programming operations. To address this limitation, GA-ICL combines semantic similarity with lightweight graph-oriented structural features, allowing the retrieval process to consider both the meaning and structural characteristics of the source code.

The proposed approach improves example selection by integrating BGE-based semantic embeddings with structural representations. A hybrid similarity mechanism assigns 90\% weight to semantic similarity and 10\% to graph similarity. This combination helps retrieve examples that are not only semantically related but also share relevant structural characteristics with the input code. Features such as conditional statements, loops, pointer usage, memory allocation, memory deallocation, and function calls provide additional information about the structure and operations of the source code. These features can help identify code patterns associated with potentially vulnerable programming practices.

Another important improvement is the use of hybrid retrieval to select the top six relevant examples for in-context learning. Instead of relying exclusively on textual similarity, the proposed approach considers structural information during example selection. The retrieved examples are then incorporated into a graph-augmented prompt and provided to the Qwen2.5-Coder-7B-Instruct model for vulnerability prediction. This process provides the LLM with additional contextual information that can support more informed classification decisions.

The experimental results demonstrate the effectiveness of GA-ICL compared with the GRACE baseline. The proposed approach achieved improvements in F1-Score across all five evaluated datasets. The F1-Score increased from 57.95\% to 76.92\% on Devign, from 35.50\% to 58.33\% on BigVul, from 42.26\% to 91.67\% on ReVeal, from 91.67\% to 95.83\% on FFmpeg, and from 90.20\% to 92.00\% on QEMU. These results indicate that combining semantic and structural information can improve the selection of relevant examples and enhance overall vulnerability detection performance.

Regarding vulnerability-type detection, the structural features used in GA-ICL provide useful information about different programming constructs and potentially vulnerable code patterns. However, the current implementation focuses on binary classification, identifying source code as SAFE or VULNERABLE rather than explicitly assigning specific vulnerability categories. Therefore, its effectiveness in detecting individual vulnerability types has not yet been independently evaluated. Overall, GA-ICL reduces the reliance on semantic similarity alone by incorporating structural information into the retrieval process. The experimental improvements demonstrate its effectiveness in general software vulnerability detection, while explicit multi-class vulnerability-type identification remains an important direction for future research.

\section{Conclusion}

This research presented a Graph-Augmented In-Context Learning (GA-ICL) framework
for software vulnerability detection using Large Language Models (LLMs). The proposed
approach combines semantic representations with lightweight structural information extracted
through Code Property Graphs (CPGs) to improve the retrieval of relevant source-code
examples and provide a richer contextual information to the language model. The retrieved
examples and structural features were incorporated into an optimized prompt for vulnerability
prediction. Experimental evaluation
against the GRACE \cite{grace2024} baseline demonstrate that the proposed approach generally achieved improved vulnerability detection performance. The results indicate that the inclusion
of structural information provides useful contextual evidence for distinguishing vulnerable
and non-vulnerable source-code patterns. Furthermore, the proposed framework showed
consistent benefits across the evaluated datasets, demonstrating the potential of combining
graph-based structural information with semantic retrieval for vulnerability detection. The framework
also provides a flexible retrieval-oriented strategy that can utilize relevant code examples
without requiring extensive retraining, making it a useful direction for improving LLM-based vulnerability detection across different software projects and datasets.

\bibliographystyle{elsarticle-num}

\end{document}